\documentclass[sigconf]{acmart}
\newif\ifarxiv
\arxivfalse
\setcopyright{none}
\renewcommand\footnotetextcopyrightpermission[1]{}

\usepackage{tikz}
\usepackage{amsmath}
\usepackage{booktabs}
\usepackage{xspace}
\usepackage{subcaption}
\usepackage{multirow}
\usepackage{xcolor}
\usepackage{enumitem}
\usepackage{makecell}
\usepackage{ifthen}

\usepackage{algorithm}
\usepackage{algpseudocode}

\usepackage{hyperref}
\usepackage{xr-hyper}

\newcommand\X{FuseFlow\xspace}

\begin{document}
\pagestyle{plain}
\thispagestyle{plain}

\title{\X: Mega Kernel system for General and Efficient Computation and Communication Overlapping}

\author{Mingjun Zhang}
\affiliation{
    \institution{Institute of Computing Technology, Chinese Academy of Sciences}
    \city{Beijing}
    \country{China}
}
\email{Mingjun.Zhang02@gmail.com}

\author{Shuyong Zhu}
\authornote{Corresponding authors.}
\affiliation{
    \institution{Institute of Computing Technology, Chinese Academy of Sciences}
    \city{Beijing}
    \country{China}
}
\email{zhushuyong@ict.ac.cn}

\author{Ruohai You}
\affiliation{
    \institution{Institute of Computing Technology, Chinese Academy of Sciences}
    \city{Beijing}
    \country{China}
}
\email{youruohai25s@ict.ac.cn}

\author{Yanmin Jia}
\affiliation{
    \institution{Infrawaves}
    \city{Beijing}
    \country{China}
}
\email{jiayanmin@infrawaves.com}

\author{Xiaohe Hu}
\affiliation{
    \institution{Infrawaves}
    \city{Beijing}
    \country{China}
}
\affiliation{
    \institution{Shanghai Innovation Institute}
    \city{Beijing}
    \country{China}
}
\email{huxiaohe@infrawaves.com}

\author{Han Zhang}
\affiliation{
    \institution{Tsinghua University}
    \city{Beijing}
    \country{China}
}
\email{zhhan@tsinghua.edu.cn}

\author{Ping Zhang}
\affiliation{
    \institution{Infrawaves}
    \city{Beijing}
    \country{China}
}
\email{zhangping@infrawaves.com}

\author{Ruya Gu}
\affiliation{
    \institution{Infrawaves}
    \city{Beijing}
    \country{China}
}
\email{guruya@infrawaves.com}

\author{Yujun Zhang}
\affiliation{
    \institution{Institute of Computing Technology, Chinese Academy of Sciences}
    \city{Beijing}
    \country{China}
}
\email{zhmj@ict.ac.cn}
\authornotemark[1]



\begin{abstract}
Tensor parallelism (TP) is widely adopted in large language model (LLM) distributed inference to satisfy the strict latency requirement.
However, TP introduces communication overhead up to 20\%, even with NVLink, a high-speed GPU interconnect.
Existing decomposition- and fusion-based approaches typically overlap individual communication operations with adjacent general matrix multiplication (GEMM). 
This pairwise scope leaves communication exposed when GEMMs are short or intervening operators (e.g., \texttt{topk} in MoE) prevent direct fusion.
Additionally, normalization, which can instead be fused into the AllReduce operation, remains on the critical path under such fusion.

To address this issue, we propose \X, a general and efficient mega kernel for both dense and MoE models that jointly fuses GEMM, communication, and normalization.
\X employs a producer-consumer pipeline with rank-interleaved swizzling and adopts chunk-level communication to address the granularity mismatch between GEMM and normalization.
To make chunk configuration fine-tuning feasible under an exponential search space, \X identifies performance-critical chunks and prunes unproductive search branches. 
\X also designs a kernel-duration simulator to predict execution time under candidate configurations, enabling \X to select efficient configurations at $O(s)$ level.
Experimental data shows that \X achieves up to 1.84$\times$ speedup through overlapping and up to 1.31$\times$ higher throughput in end-to-end inference.
\end{abstract}

\maketitle

\section{Introduction}
\label{sec:introduction}

Recent advances in generative models have enabled a wide range of applications, including chatbots~\cite{chatgpt,grattafiori2024llama,liu2024deepseek}, code assistants~\cite{claudecode,chen2021evaluating}, and autonomous agents~\cite{openclaw,huang2024understanding}.
To improve model capabilities, generative models have grown substantially in size.
For instance, Kimi-K3~\cite{team2026kimi-k3} and DeepSeek-V4-Pro~\cite{xu2026deepseek} scale to 2.8 trillion and 1.6 trillion parameters, respectively.
However, even NVIDIA's Blackwell GPUs~\cite{blackwell} offer only up to 288 GB of device memory, making single-GPU deployment infeasible for such large models.
Moreover, strict inference latency requirements further motivate distributing computation across multiple GPUs.

Modern inference frameworks~\cite{kwon2023vllm,zheng2024sglang} employ various parallelism strategies to partition parameters across GPUs.
Among them, tensor parallelism (TP)~\cite{shoeybi2019megatron} is widely adopted for intra-node distributed inference.
Since TP partitions linear-layer weights across GPUs, it requires additional communication to aggregate their partial results.
Specifically, in a typical Transformer layer~\cite{vaswani2017attention}, TP introduces two AllReduce operations, following the attention output and MLP down projections.
As shown in previous works~\cite{chang2024flux,gond2026tokenweave}, communication can account for up to 20\% of inference latency, even with NVLink, a high-speed GPU interconnect.

To mitigate this communication overhead, prior works have explored overlapping communication with computation.
Specifically, these works typically overlap TP communication with adjacent computation operators, primarily general matrix multiplication (GEMM).
However, strict data dependencies between them prevent straightforward concurrent execution.
Communication may require the outputs of a preceding GEMM, while a subsequent GEMM may depend on the communicated results.
To address this challenge, existing works mainly adopt two strategies.
(1) Decomposition-based methods~\cite{wang2024domino,async_tp,zhu2025nanoflow,gond2026tokenweave} divide GEMM output tensors into smaller sub tensors, enabling asynchronous overlap between communication for the current tensor and computation for the next one.
Computation and communication are executed in separate kernels, typically invoked through cuBLAS~\cite{cublas} and NCCL~\cite{nccl} APIs, respectively.
They are often overlapped across different CUDA streams.
(2) Fusion-based methods~\cite{chang2024flux,zheng2025tilelink,qiang2026syncopate} integrate GEMM computation and communication into a single GPU kernel.
A GEMM partitions its output matrix into independent tiles, each typically computed by a GPU thread block.
Communication can thus be overlapped with the GEMM computation at tile granularity, without waiting for the whole computation kernel to finish.

However, both strategies have limitations in generality and efficiency.
Decomposition-based methods compromise GEMM efficiency, especially for small GEMM workloads, and incur additional kernel-launch overhead.
Although fusion-based methods avoid these overheads, they typically follow a pairwise fusion paradigm that combines one GEMM with one communication collective.
This design still suffers from two limitations.
First, since pairwise fusion relies on the adjacent GEMM to overlap communication, communication can remain exposed when the GEMM is not sufficiently large.
For instance, the output and QKV projections are often short and provide limited computation to overlap the corresponding communication.
What's worse, pairwise fusion has limited applicability to Mixture-of-Experts (MoE) models, where intervening operators, such as \texttt{topk} routing and AlltoAll, separate expert GEMMs from TP collectives.
This prevents direct fusion and leaves the corresponding communication exposed.
Second, GEMM-based methods overlook normalization, leaving it on the forward critical path.
However, as demonstrated by TokenWeave~\cite{gond2026tokenweave} and implemented in modern inference engines~\cite{kwon2023vllm,zheng2024sglang}, ReduceScatter, normalization, and AllGather can be fused into one single kernel. 
After reduction completes a token row, the kernel can directly compute and apply its normalization before distributing the normalized results.

These limitations motivate us to explore a broader fusion strategy.
We observe that \textit{GEMM, ReduceScatter, normalization, and AllGather can be jointly integrated into a single mega kernel}, enabling fine-grained overlap across multiple operators.
For dense models, the longer MLP-1 and MLP-2 GEMMs provide sufficient computation to overlap communication and normalization that cannot be fully hidden by the shorter QKV and output projections.
For MoE models, the expanded fusion scope enables ReduceScatter and AllGather to overlap with computation, even when intermediate operators prevent their direct fusion with adjacent GEMMs.
Thus, this four-operator fusion paradigm enables a general and efficient fusion strategy for both dense and MoE models.

However, existing pairwise fusion methods cannot be directly extended to four-operator mega kernels due to two key challenges.
First, \textit{building an efficient four-operator pipeline} requires coordinating different execution patterns.
Existing pairwise fusion methods typically follow GEMM's standard tile scheduling, which only prioritizes memory locality.
However, directly reusing this scheduling strategy can lead to imbalanced communication workloads across TP ranks or stall GEMM on unavailable inputs.
Moreover, GEMM operates at tile granularity, whereas normalization requires complete rows, which incurs granularity mismatch.
Thus, simply communication at tile or row granularity conflicts with the execution pattern of the other.
Meanwhile, coordinating these operators introduces additional synchronization overhead, which may compromise overall efficiency.
Second, \textit{communication tuning} becomes more challenging in a four-operator pipeline.
Unlike pairwise fusion, communication scheduling affects both how quickly upstream computation results are consumed and when inputs become ready for downstream computation.
Thus, determining the optimal communication configuration is non-trivial.
Jointly tuning communication configurations introduces an exponential search space (detailed in \S\ref{subsec:design_space}), making exhaustive tuning infeasible.

In this paper, we propose \X, a general and efficient mega kernel for both dense and MoE models that jointly fuses GEMM, communication, and normalization.
\X designs a three-stage producer-consumer pipeline using warp specialization.
It introduces \textit{rank-interleaved swizzling} to balance execution progress across TP ranks, and \textit{chunk-level communication} to address the granularity mismatch between tile-based GEMM and row-wise normalization.
To reduce tuning overhead, \X introduces \textit{pruning-based communication tuning}.
It identifies \textit{performance-critical chunks} where communication progress becomes imbalanced across TP ranks, and selectively adjusts their chunk sizes and execution order.
\X further develops a \textit{kernel-duration simulator} that estimates candidate performance, allowing \X to profile only a small set of promising configurations on GPUs.
Experimental data shows that \X achieves up to 1.84$\times$ operator-level speedup, 1.28$\times$ end-to-end latency speedup, and 1.31$\times$ throughput improvement across dense and MoE models.
Moreover, \X reduces configuration tuning time by up to 153.3$\times$ while retaining at least 98.6\% of the optimal performance.

In summary, this paper makes the following contributions:
\begin{itemize}
    \item We identify the limitations of existing pairwise overlapping methods and highlight two key challenges in extending fusion to mega kernels (\S\ref{sec:background}).

    \item We propose \X, a general and efficient mega-kernel system for distributed LLM inference.
    We design a producer-consumer pipeline with rank-interleaved swizzling and chunk-level communication (\S\ref{sec:system_design}).
    We further design pruning-based communication tuning and a kernel-duration simulator to efficiently select communication configurations (\S\ref{sec:chunk_tuning}).

    \item We implement \X and evaluate it across representative models (\S\ref{sec:evaluation}).
    Experimental results show that \X achieves up to 1.84$\times$ operator-level speedup, 1.28$\times$ end-to-end latency speedup, and 1.31$\times$ throughput improvement, while accelerating configuration tuning by up to 153.3$\times$.
\end{itemize}
\section{Background and Motivation}
\label{sec:background}

\subsection{Distributed Inference}
\label{sec:background_distributed_inference}

The rapid growth in large language model size has outpaced the memory capacity of individual GPUs, making distributed inference increasingly necessary.
For instance, Kimi-K3~\cite{team2026kimi-k3} and DeepSeek-V4-Pro~\cite{xu2026deepseek} scale to 2.8 trillion and 1.6 trillion parameters, respectively, whereas even NVIDIA's Blackwell GPUs~\cite{blackwell} offer only up to 288 GB of device memory.
Beyond memory constraints, the strict latency service-level objectives (SLOs) further motivate distributing computation across multiple GPUs.

\begin{figure}[t]
     \centering
     \includegraphics[width=0.98\linewidth]{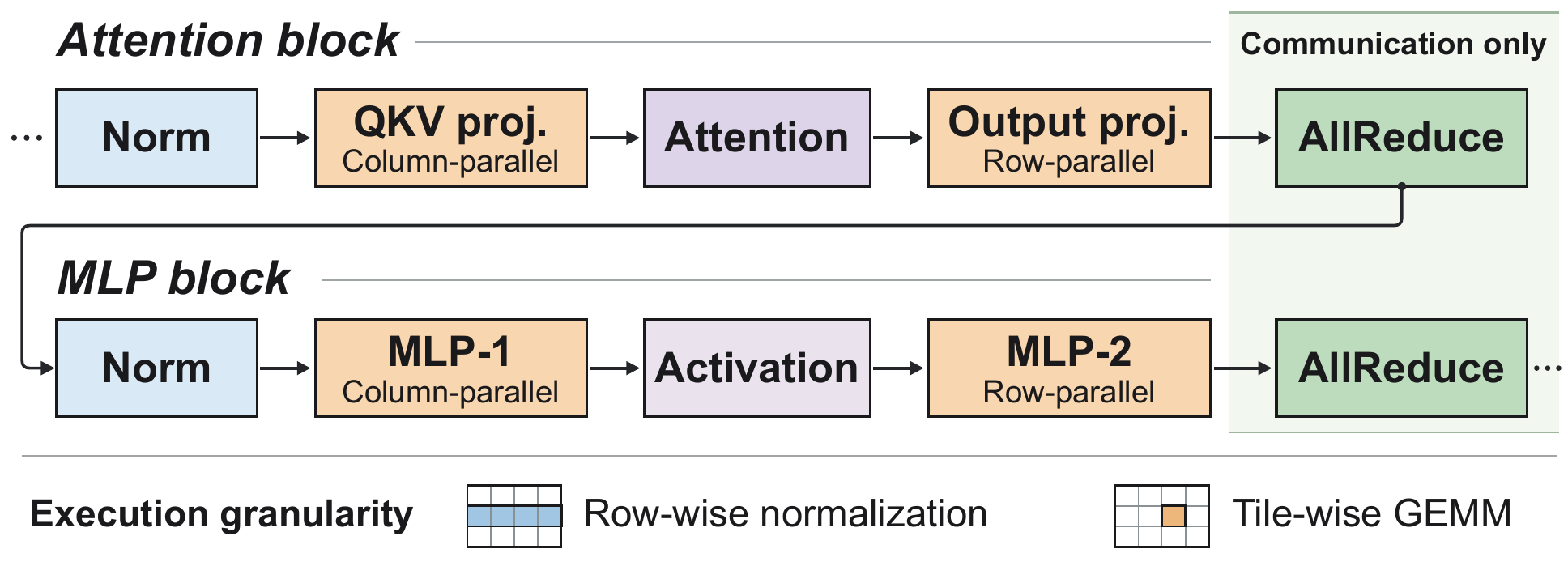}
     \vspace{-1\baselineskip}
     \caption[Caption for LOF]{Workflow of one typical LLM layer with TP.}
     \label{fig:llm_layer_architecture}
     \vspace{-1\baselineskip}
\end{figure}

\noindent\textbf{Tensor Parallelism.}
TP is the most widely used parallelism strategy for intra-node distributed LLM serving. 
TP partitions linear-layer weights across GPUs, allowing each GPU to perform a subset of the computation. 
As shown in Figure~\ref{fig:llm_layer_architecture}, the attention block first normalizes the input hidden states, followed by a column-parallel QKV projection and local attention computation. 
The subsequent row-parallel output projection produces partial results, which are aggregated across GPUs through an AllReduce communication. 
Similarly, the MLP block consists of normalization, a column-parallel projection (MLP-1), an activation function, and a row-parallel projection (MLP-2). 
An AllReduce operation is performed after MLP-2 to aggregate the partial outputs. 
Thus, each forward layer requires two AllReduce operations for TP.
As is discussed in previous works~\cite{chang2024flux,gond2026tokenweave}, the communication overhead introduced by TP can reach 20\% even with NVLink.

\noindent\textbf{Computation Characteristics.}
Within each layer, the computation operators exhibit distinct GPU execution characteristics, including work granularity, execution ordering, and data dependencies.
GEMMs, including QKV projection, output projection, MLP-1, and MLP-2, partition their output matrices into independent tiles, each typically computed by a GPU thread block (CTA). 
GEMMs typically reorder tile execution by block swizzling~\cite{cutlass} to enhance memory access efficiency.
The execution of a GEMM involves the main loop and the epilogue. 
The main loop performs the core multiply-accumulate operations and accounts for the majority of the GEMM duration, while the epilogue finalizes the results through optional element-wise operations, such as bias addition or activation, before writing the output tiles to global memory.
As a result, GEMM execution follows a wave-based pattern, with individual tiles producing their outputs upon completion of their respective epilogues.
And FlashOverlap~\cite{hong2026flashoverlap} empirically demonstrates that CTAs within the same wave complete their assigned tiles at approximately the same time.
In contrast, normalization executes at row granularity, where each row corresponds to the hidden states of a token.
Typically, each CTA processes one row, with threads loading different elements and cooperatively performing reductions to compute row-wise statistics (e.g., variance).
Unlike GEMM tiles, which can be computed independently, normalization requires coordination among threads within each row due to the dependencies introduced by statistical reductions.
These distinctions in execution granularity, scheduling order, and data dependencies fundamentally pose different challenges for overlapping computation with communication.

\subsection{Related works}
\label{sec:background_related_works}

Overlapping computation and communication has emerged as an effective method to mitigate communication overhead.
However, achieving such overlapping is non-trivial due to data dependencies between computation and communication.
Previous works generally fall into two categories:
(1) Decomposition-based strategies split computation kernels into smaller kernels and launch communication kernels once each sub-kernel completes.
(2) Fusion-based strategies combine computation and communication into one single fused kernel, typically using warp specialization to enable fine-grained overlapping.

\noindent\textbf{Decomposition-based Strategies.}
Decomposition-based methods divide computations into smaller units, allowing communication to start before the entire computation kernel finishes. 
CoCoNet~\cite{jangda2022coconet} and Wang et al.~\cite{wang2022overlap} use compiler-based techniques to coordinate partial computation with its dependent communication. 
MegaScale~\cite{jiang2024megascale}, Domino~\cite{wang2024domino}, and AsyncTP~\cite{async_tp} apply similar techniques to distributed LLM training. 
Centauri~\cite{chen2024centauri} further explores different communication partitions to improve overlapping efficiency. 
For LLM inference, NanoFlow~\cite{zhu2025nanoflow} divides incoming batches into nano-batches and schedules them across separate CUDA streams and SM partitions. 
TokenWeave~\cite{gond2026tokenweave} fuses AllReduce and RMSNorm into one single kernel with Multimem Parallel Thread Execution (PTX) instructions.
However, its overlap mechanism still relies on decomposition, adopting a wave-aware two-way token splitting method.
Though decomposition can offer opportunity for overlapping computation and communication, it can reduce GEMM efficiency due to GPU underutilization and additional kernel launches.
Moreover, decomposition-based methods naturally cannot achieve fine-grained overlapping, which makes it sub-optimal.

\noindent\textbf{Fusion-based Strategies.}
Fusion-based methods avoid splitting GEMMs into multiple smaller kernels, preserving computation efficiency while enabling fine-grained overlap. 
FLUX~\cite{chang2024flux} integrates communication into GEMM kernels, allowing communication to proceed as individual tiles complete. 
Flash\allowbreak Overlap~\cite{hong2026flashoverlap} takes a different approach. 
It uses tile-level signaling to trigger NCCL communication without compromising the mainloop phase of GEMM.
To reduce the development effort, TileLink~\cite{zheng2025tilelink} and Syncopate~\cite{qiang2026syncopate} introduce compiler-based approaches. 
TileLink uses tile-centric primitives to decouple computation and communication specifications and automatically generate fused kernels. 
Syncopate further introduces a chunk-based communication abstraction and jointly tunes communication granularity, transfer instructions, and tile scheduling.
Despite enabling fine-grained overlapping, these approaches still fall short in several aspects, as discussed below.

\subsection{Motivation}
\label{sec:background_motivation}

\begin{figure}[t]
     \centering
     \includegraphics[width=0.98\linewidth]{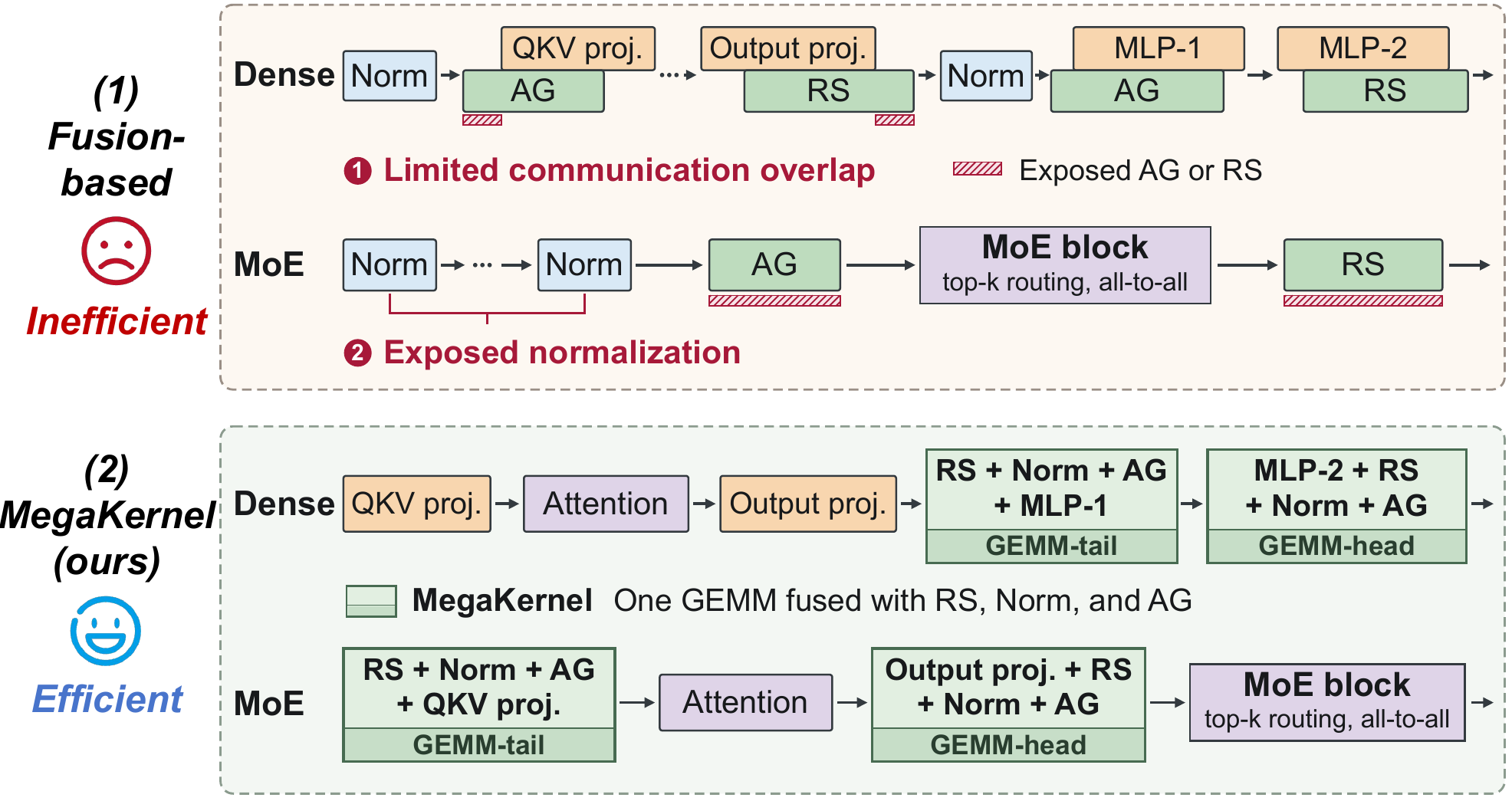}
     \vspace{-0.5\baselineskip}
     \caption[Caption for LOF]{Fusion-based methods compared to the proposed Mega kernel method.}
     \label{fig:motivation_comparision}
     \vspace{-1\baselineskip}
\end{figure}
Although fusion-based methods enable fine-grained overlap between GEMM and communication, we conclude them still inefficient due to following two limitations (Figure~\ref{fig:motivation_comparision}).

First, existing fusion-based methods typically rely on adjacent GEMMs to overlap communication. 
However, communication remains exposed when the GEMM is too short to hide its latency or when intermediate operators prevent direct fusion. 
In practice, sequence parallelism (SP) decomposes AllReduce into ReduceScatter and AllGather, allowing normalization to operate on partitioned tokens between them. 
Under this configuration, the output projection, QKV projection, MLP-1, and MLP-2 are potential GEMMs for overlapping communication. 
\begin{figure}[t]
     \centering
     \includegraphics[width=1\linewidth]{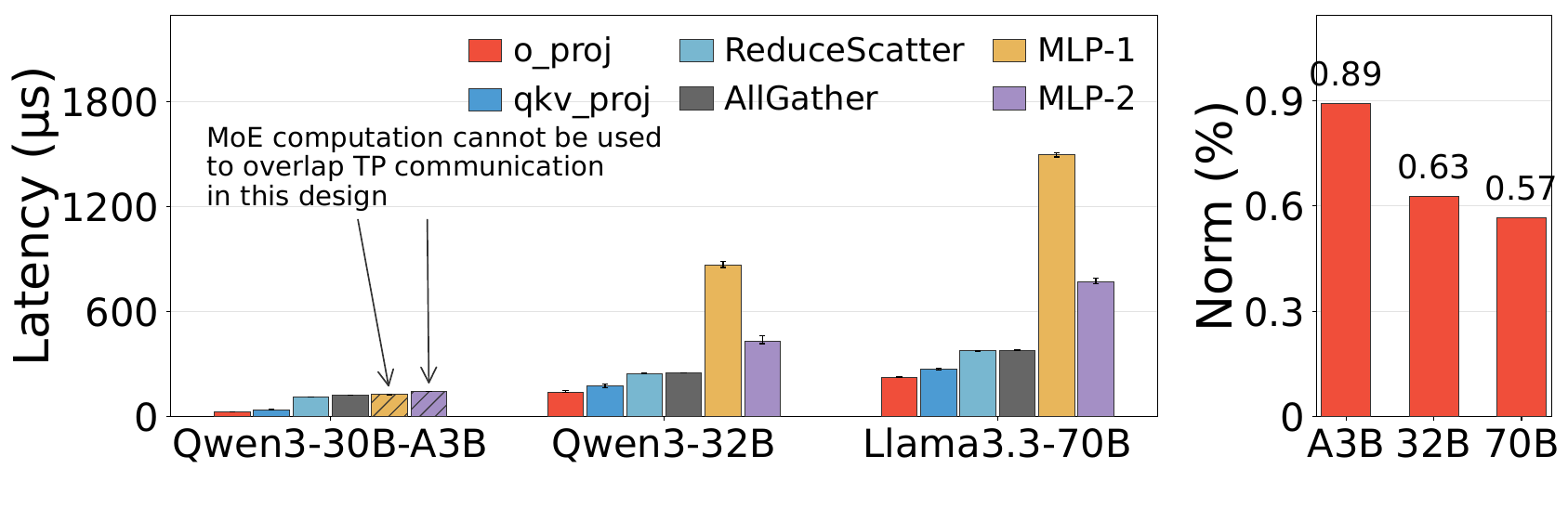}
     \vspace{-2.5\baselineskip}
     \caption[Caption for LOF]{Motivation experiment results under TP8. (a) GEMM and communication latencies across different models. (b) Fraction of end-to-end inference latency spent on normalization, even with SP enabled.}
     \label{fig:motivation_experiment_results}
     \vspace{-1.5\baselineskip}
\end{figure}
As shown in Figure~\ref{fig:motivation_experiment_results}(a), the two MLP projections provide sufficient computation to hide most of the communication, whereas the output and QKV projections are too short to do so, leaving communication latency exposed. 
The limitation is more pronounced in MoE models, where the MLP block is replaced by expert computation. 
Intermediate operators, including \texttt{topk} routing and AlltoAll communication, can prevent direct fusion between expert GEMMs and TP collectives. 
As a result, the corresponding ReduceScatter and AllGather operations remain exposed on the forward critical path.

Second, existing GEMM-based fusion methods do not overlap normalization with communication. 
As demonstrated by TokenWeave~\cite{gond2026tokenweave} and implemented in modern inference engines~\cite{kwon2023vllm,zheng2024sglang}, ReduceScatter, normalization, and AllGather can be fused into one single kernel easily. 
Each GPU performs normalization on its reduced token partition before AllGather distributes the results, reducing redundant computation and intermediate global memory accesses. 
However, existing GEMM-based fusion methods fail to exploit this opportunity, leaving normalization on the critical path.
As shown in Figure~\ref{fig:motivation_experiment_results}(b), normalization still accounts for up to 1\% of end-to-end inference latency, even with SP enabled.

\begin{figure*}[t!]
    \includegraphics[width=1\linewidth]{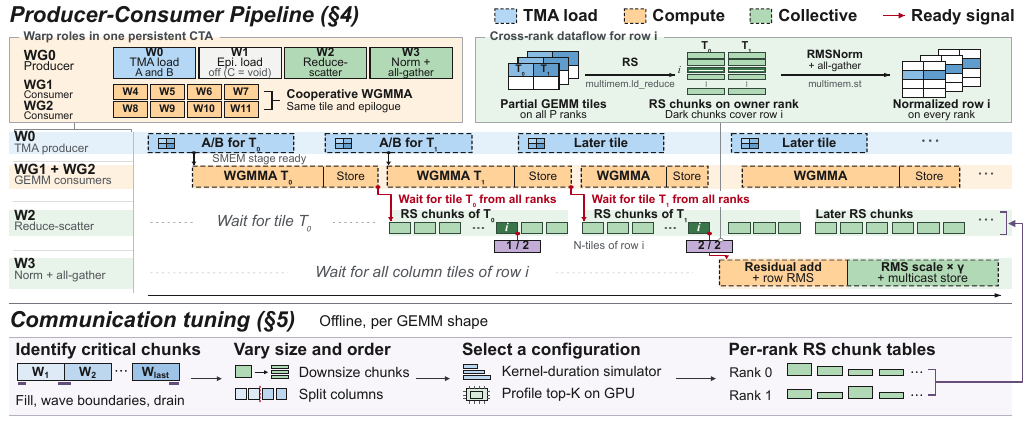}
    \centering
    \vspace{-1\baselineskip}
    \caption[Caption for LOF]{System overview. \X adopts a three-stage producer-consumer pipeline with communication tuning.}
    \label{fig:overview_design}
\end{figure*}
These limitations indicate that pairwise fusion between GEMM and communication is insufficient to fully exploit overlapping opportunities.
This motivates us to explore a new general and efficient fusion paradigm.
We observe that \textit{GEMM, ReduceScatter, normalization, and AllGather can in fact be integrated into one single mega kernel}, enabling finer-grained overlapping.
For dense models, the longer MLP-1 and MLP-2 GEMM computations provide sufficient opportunities to overlap communication and normalization that cannot be hidden by the shorter output and QKV projections.
For MoE models, this broader fusion scope also allows us to overlap ReduceScatter and AllGather operations that would otherwise remain exposed due to intervening operators.
However, implementing such four-operator mega kernels is non-trivial.

\textbf{Challenge 1: Efficient Mega Kernel Pipeline.}
Integrating four operators into one kernel requires building a fundamentally redesigned execution pipeline.
However, it is non-trivial due to two key challenges.
First, conventional GEMM tile block swizzling~\cite{cutlass} only prioritizes memory locality without considering communication progress across TP ranks.
Directly reusing this strategy may concentrate ReduceScatter workloads on a few ranks or stall GEMM on unavailable inputs.
Second, GEMM operates at tile granularity, whereas normalization requires complete token rows, which introduces granularity mismatch.
Tile-grained communication may delay normalization, while row-grained communication conflicts with GEMM's execution pattern.
Integrating these operators into one single mega kernel also introduces additional synchronization overhead, further compromising pipeline execution efficiency.

\textbf{Challenge 2: Communication Fine-tuning.}
In a four-operator pipeline, communication scheduling determines both when upstream results are consumed and when downstream inputs become ready.
Thus, maximizing communication throughput alone does not necessarily minimize kernel latency.
Larger data sizes improve communication bandwidth utilization, but delay the execution of subsequent pipeline stages and reduce overlapping opportunities.
They may also increase register and shared memory contention of GPU.
However, exhaustively exploring all possible communication configurations incurs exponential search complexity (\S~\ref{subsec:design_space}), making tuning infeasible in practice.
The key challenge is thus to prune the search space and identify the optimal configuration within an acceptable tuning time.
\section{Overview}
\label{sec:overview_design}

Figure~\ref{fig:overview_design} illustrates the overview design of \X.
For kernel execution, we fuse GEMM, ReduceScatter, normalization, and AllGather into one single mega kernel using warp specialization.
Depending on the position of GEMM, \X implements two mega kernels: GEMM-head (GEMM\allowbreak +RS+Norm+AG) and GEMM-tail (RS+Norm+AG+GEMM).
\X introduces rank-interleaved swizzling to coordinate computation with communication progress across TP ranks.
\X further introduces a chunk-level communication abstraction to reconcile the granularity mismatch between tile-based GEMM execution and row-wise normalization, enabling an efficient data pipeline.
For communication tuning, \X optimizes the chunk sizes and execution orders to minimize overall kernel latency.
Rather than exhaustively exploring all configurations, \X identifies performance-critical chunks and only selectively adjusts these chunks through \textit{column splitting} and \textit{chunk downsizing}.
To efficiently evaluate candidate configurations, \X employs a kernel-duration simulator and profiles only the most promising candidates on GPUs.
\section{Mega Kernel Design}
\label{sec:system_design}

In this section, we present the overall mega kernel design of \X.
We begin by introducing a three-stage producer-consumer pipeline using warp specialization.
We then describe a swizzling strategy and a chunk-level communication abstraction to improve the overall pipeline efficiency.
In the end, we formulate the chunk configuration tuning problem and characterize its exponential search space, motivating efficient search-space pruning.

\subsection{Producer-Consumer Pipeline}
\label{subsec:producer_consumer_pipeline}
\begin{figure}[t]
     \centering
     \includegraphics[width=1\linewidth]{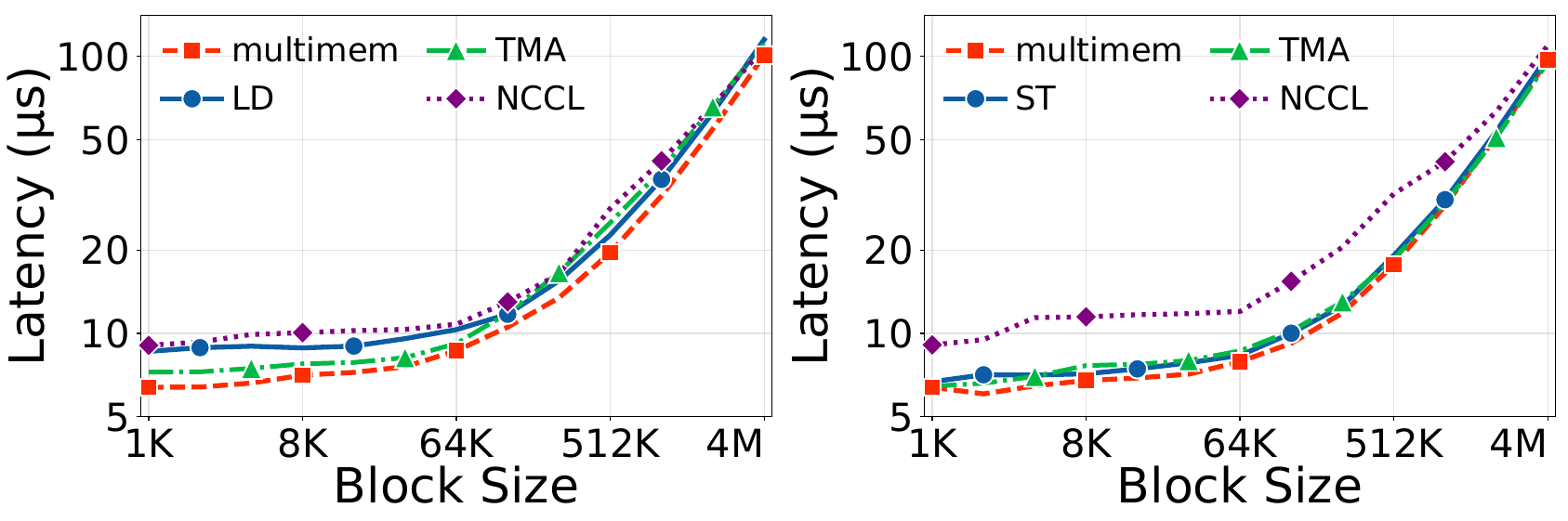}
     \vspace{-1.5\baselineskip}
     \caption[Caption for LOF]{Latency of different communication backends across varying message sizes.}
     \label{fig:rs_ag_latency}
     \vspace{-2\baselineskip}
\end{figure}

The mega kernel adopts a three-stage producer-consumer pipeline, where each stage consumes the outputs produced by the preceding stage.
Specifically, we preserve the original GEMM warp roles, including the TMA load warp for data movement, the MMA warp for matrix computation, and the epilogue warp for output processing.
We dedicate two additional warps: an RS warp for ReduceScatter and a NormAG warp for normalization and AllGather.
To reduce communication instruction overhead and global memory traffic, both communication stages use Multimem PTX instructions, i.e., \texttt{multimem.ld\_reduce} for ReduceScatter and \texttt{multimem.st} for AllGather.
As shown in Figure~\ref{fig:rs_ag_latency}, Multimem achieves lower latency than conventional LD/ST, TMA, and NCCL-based communication across varying message sizes, which is also adopted in previous works~\cite{gond2026tokenweave}.

Figure~\ref{fig:overview_design} takes the GEMM-head mega kernel as an example to illustrate the pipeline execution.
The GEMM kernel preserves its original prologue and mainloop phase. 
Once an output tile is computed, the epilogue writes it to a symmetric memory buffer accessible through Multimem and atomically increments its completion counter.
When the counter reaches the TP world size, the corresponding tile has been produced by all ranks and is ready for ReduceScatter.
The specialized RS warp then performs the reduction using \texttt{multimem.ld\_reduce} PTX.
Upon completion, it increments the row counters associated with the reduced tile.
The NormAG warp inspects these counters and starts normalization once all column tiles of a row have completed.
It then performs row-wise normalization and distributes the normalized results through AllGather using \texttt{multimem.st} PTX.
In this way, GEMM continues producing output tiles while RS and NormAG process previously completed data.

The GEMM-tail mega kernel follows the same pipeline with a reversed execution order.
The RS warp first reduces available communication chunks using \texttt{multimem.ld\_reduce}.
Once all column chunks of a row have been reduced, the NormAG warp performs row-wise normalization and issues the corresponding AllGather stores.
Unlike GEMM-head, where completed GEMM tiles trigger subsequent communication, GEMM-tail requires all rows of an input tile to complete ReduceScatter, normalization, and AllGather before the corresponding GEMM computation.
Once the input tile becomes ready, GEMM proceeds while RS and NormAG continue preparing inputs for subsequent tiles.
Both mega kernels share the same overall architecture but differ in their producer-consumer dependencies.

\begin{figure}[t]
     \centering
     \includegraphics[width=1\linewidth]{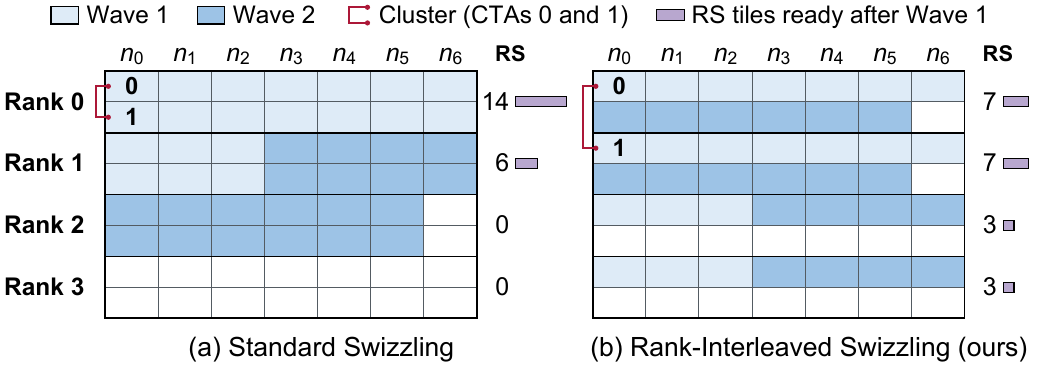}
     \vspace{-1.5\baselineskip}
     \caption[Caption for LOF]{Illustration of different swizzling strategies.}
     \label{fig:swizzling_strategy}
     \vspace{-1\baselineskip}
\end{figure}

\noindent\textbf{Rank-Interleaved Swizzling.}
Like conventional along-$N$, we schedule GEMM tiles along the $N$ dimension to maintain L2 cache locality and align with the row-wise data dependencies of normalization.
However, as shown in Figure~\ref{fig:swizzling_strategy}(a), standard swizzling assigns the two CTAs within each cluster to adjacent rows of the same TP rank and traverses these clusters from top to bottom, processing one rank's rows before moving to the next.
This ordering is inefficient for both mega kernel pipelines.
For GEMM-head, early GEMM waves produce ready tiles for only a few ranks under such swizzling, concentrating ReduceScatter workloads on these ranks while leaving the RS warps of other ranks idle.
For GEMM-tail, upstream NormAG produces ready input tiles across TP ranks at similar rates, whereas GEMM only processes from top to bottom, potentially stalling on unavailable tiles while others are ready.

To address this, \X introduces \textit{rank-\allowbreak inter\allowbreak leaved swizzling} while preserving the $N$-direction traversal.
We take a cluster size of two as an example, as illustrated in Figure~\ref{fig:swizzling_strategy}(b).
CTA 0 and CTA 1 within each cluster compute tiles at the same $N$ coordinate, covering rows assigned to two adjacent TP ranks, respectively.
Our strategy retains the along-$N$ traversal, processing all column tiles of these two tile rows before moving to other rows.
Unlike standard swizzling, which continues with the next adjacent tile rows of the same rank, rank-interleaved swizzling switches to tile rows belonging to other TP ranks.
For example, after completing the tile rows of rank 0 and rank 1, the scheduler directly moves to rank 2 and rank 3, rather than continuing with the next rows of rank 0 and rank 1.
Only after visiting all TP ranks does the scheduler return to the next tile rows of rank 0 and rank 1.
This strategy balances downstream ReduceScatter workloads for GEMM-head and aligns GEMM consumption with upstream data readiness for GEMM-tail.

\noindent\textbf{Chunk-level Communication.}
As discussed in \S\ref{sec:background_motivation}, the granularity mismatch between GEMM and normalization makes it non-trivial to efficiently coordinate communication across the producer-consumer pipeline.
Concretely, assigning an entire tile to one RS warp requires multiple sequential reduction batches due to limited register capacity, delaying row completion.
To address this mismatch, \X introduces \textit{chunk-level communication}, which decouples ReduceScatter scheduling from the original GEMM tile boundaries.
Our insight stems from a key observation about the inner property of Multimem instructions.
Specifically, each vectorized \texttt{multimem.ld\_reduce} instruction returns 16 bytes per active lane, with all participating lanes collectively processing a row segment corresponding to one column tile (Suppose \texttt{TileN}=256).
Each RS warp can hold at most $\mathit{Vec}$ such vectors per lane without spilling due to register constraints.
Based on this observation, we partition the ReduceScatter region into communication chunks, each spanning $C_h$ consecutive rows and $C_w$ adjacent column tiles, subject to $C_h C_w \leq \mathit{Vec}$, as can be seen in Figure~\ref{fig:chunk_level_communication}.

Unlike tile-level communication, a GEMM tile can be divided into multiple chunks, each serving as an independent communication task.
Instead of assigning an entire tile to one RS warp, available RS warps dynamically claim chunks from a shared counter.
This allows multiple warps to process different portions of the same tile concurrently, avoiding the sequential execution imposed by tile-level assignment.
By default, \X schedules chunks along the $N$ dimension before advancing to the next $C_h$ rows, prioritizing the completion of earlier rows and thus reducing downstream normalization stalls.
After reducing a chunk, the RS warp updates the completion counters of its affected rows.
For GEMM-head, NormAG starts once all column segments of a row have been reduced.
For GEMM-tail, the downstream GEMM starts once all rows of its required input tile have completed normalization and AllGather.
Thus, chunk-level communication allows RS warps to schedule work independently of GEMM tile boundaries while preserving the data dependencies of both pipelines.

However, chunk-level communication introduces additional synchronization overhead, which compromises kernel efficiency.
After deep dive, we conclude four synchronization overheads for each chunk: polling GEMM tile readiness flags, updating the counters used to reset these flags for the next invocation, notifying NormAG of completed rows, and claiming the next chunk from a shared counter.
Among them, only readiness checking and row notification enforce strict dependencies, while flag-reset counting only requires the flags to have been observed, and chunk claiming is independent of the current reduction.
Based on these observations, \X proposes \textit{dependency-aware synchronization overlapping}.
Specifically, \X issues flag-reset counter updates immediately after flag polling, allowing them to overlap with the round-trip latency of subsequent communication.
It also claims the next chunk without waiting for the counter updates to complete.
This design removes redundant synchronization from the RS critical path while preserving the necessary data dependencies.

\subsection{Design Space}
\label{subsec:design_space}

\begin{figure}[t]
     \centering
     \includegraphics[width=1\linewidth]{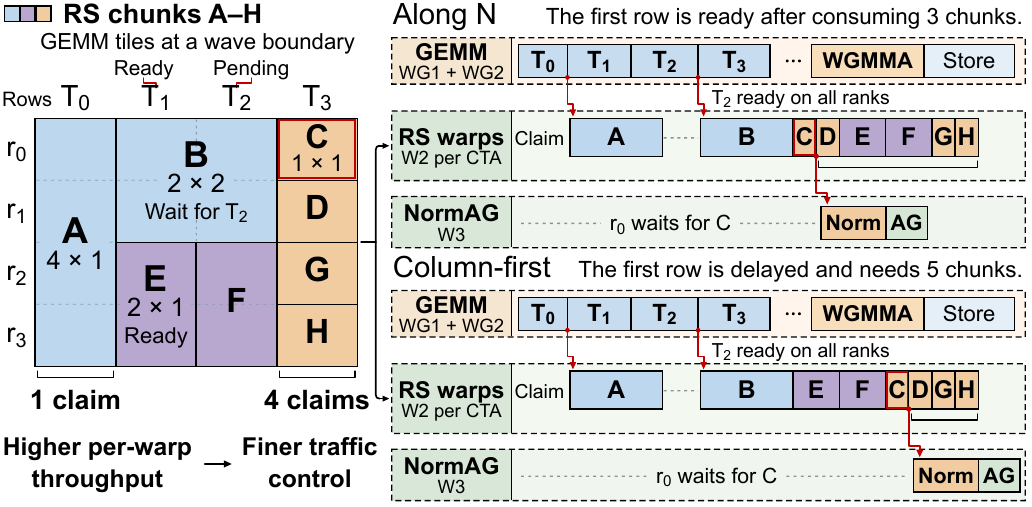}
     \vspace{-1.5\baselineskip}
     \caption[Caption for LOF]{Illustration of chunk-level communication.}
     \label{fig:chunk_level_communication}
\end{figure}

The chunk configuration determines how each rank partitions and schedules communication.
Finding the optimal configuration requires jointly tuning chunk size and execution order, as illustrated in Figure~\ref{fig:chunk_level_communication}.
Larger chunks improve per-warp throughput and reduce synchronization overhead, but may delay communication until all required source GEMM tiles are ready.
In contrast, smaller chunks enable finer-grained communication control, but may underutilize the intra-node link bandwidth.
Additionally, chunk execution order affects both downstream row readiness and communication contention.
Although an along-$N$ traversal accelerates row completion, it may initiate AllGather while substantial ReduceScatter traffic remains in flight.
The resulting bandwidth contention can slow down subsequent ReduceScatter operations, thereby delaying the AllGather of later rows.
These two tuning dimensions give rise to an exponentially growing configuration space.
Suppose each rank processes $R$ rows and $T_N$ column tiles, with $S$ valid partitions for every $\mathit{Vec}$ row-tile units.
The search space can reach $S^{PRT_N/\mathit{Vec}}$ across $P$ ranks, even without considering chunk execution order, which makes exhaustive tuning infeasible.

\section{Pruning-Based Communication Tuning}
\label{sec:chunk_tuning}

In this section, we begin by analyzing the bottleneck of this tuning problem, and propose a heuristic to identify performance-critical chunks.
We then implement a kernel-duration simulator to estimate the end-to-end latency of the mega kernel, enabling efficient evaluation and selection of optimized chunk configurations.



\subsection{Performance-critical Chunks}

\begin{figure}[t]
     \centering
     \includegraphics[width=1\linewidth]{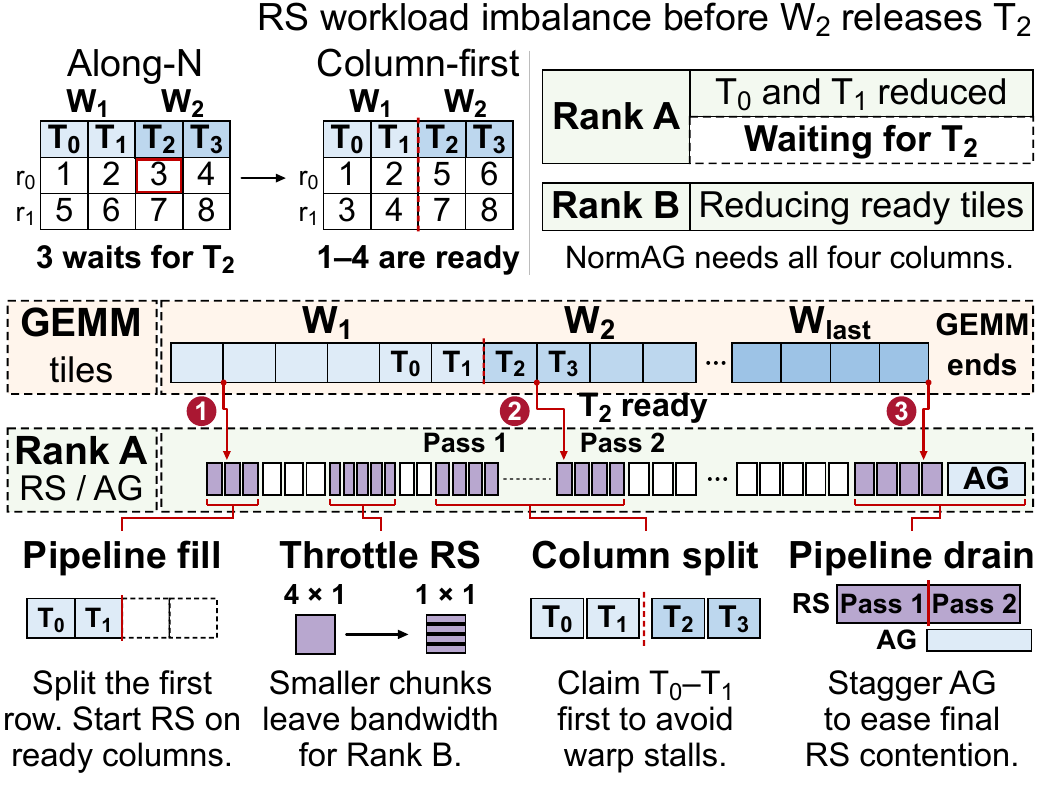}
     \vspace{-1\baselineskip}
     \caption[Caption for LOF]{Performance-critical chunks identification.}
     \label{fig:critical_chunks}
     \vspace{-1\baselineskip}
\end{figure}

Exhaustive tuning is infeasible due to the exponential search space.
To prune this space, we first build on two key insights.
(1) \textit{ReduceScatter dominates communication progress.}
Each \texttt{multimem.ld\_\allowbreak reduce} instruction must wait for the reduced data to return into registers, whereas \texttt{multimem.st} can issue AllGather stores asynchronously.
Thus, pipeline progress largely depends on how quickly RS produces complete rows for NormAG.
(2) \textit{Under balanced rank execution, the largest chunk size with along-$N$ traversal is optimal.}
A chunk of the maximum size ($C_h C_w = \mathit{Vec}$) keeps the most data in flight per RS warp, and issuing chunks along the $N$ dimension completes rows at the highest rate.
When all ranks progress at similar rates, reducing chunk size incurs additional synchronization overhead and underutilized bandwidth, while changing the execution order delays row completion.
Either modification can turn the affected rank into a straggler, directly compromising efficiency.

Based on these insights, a naive solution is to keep the maximum chunk size and issue them along the $N$ dimension.
Notably, the shape of this chunk depends on whether GEMM or communication dominates the kernel.
When GEMM dominates, ReduceScatter can finish ahead of the next GEMM wave, making earlier AllGather execution more important.
We therefore choose $C_h=1$ ($1 \times \mathit{Vec}$) to complete individual rows earlier.
When communication dominates, reducing the time required to complete ReduceScatter becomes more important.
We thus choose $C_w=1$ ($\mathit{Vec} \times 1$) to minimize the flag polling overhead and maximize ReduceScatter efficiency.
However, ranks do not remain balanced across kernel execution, which makes a fixed chunk size and order sub-optimal.
The key to pruning is therefore to identify when such imbalance occurs and tune only the chunks at these moments, which we call \textit{performance-critical chunks}.
After deep dive, we conclude performance-critical chunks to only three positions of the kernel (Figure~\ref{fig:critical_chunks}).

\textit{\textbf{Observation 1}: The first GEMM wave stalls last-scheduled ranks.}
The first GEMM wave may end before all column tiles of a row block are produced for the last-scheduled ranks.
Under along-$N$ traversal, their RS warps may wait for unavailable chunks while other chunks in the same row block are ready.
This leaves some RS warps stalling unnecessarily, delaying row completion and subsequent AllGather.
Notably, this case does not arise in GEMM-tail, where ReduceScatter inputs are already available at kernel launch.

\textit{\textbf{Observation 2}: GEMM wave boundaries create uneven RS workloads.}
For GEMM-head, at each GEMM wave boundary, some ranks have only a few ready chunks produced in one row block and must wait for the next wave to produce the remaining tiles, while other ranks have completed rows to consume and can issue subsequent AllGather directly.
For GEMM-tail, some ranks have already produced the inputs required by the current GEMM wave and proceed to process chunks for later waves, while others are still processing the current wave's inputs.
In both cases, accelerating ranks at these moments brings limited benefit.
Concretely, for GEMM-head, their subsequent rows cannot be completed until the next GEMM wave arrives, whereas for GEMM-tail, preparing inputs for later waves cannot accelerate the current wave execution.
Instead, these ranks can yield bandwidth to lagging ranks, allowing the latter to make faster progress and accelerating the critical path.

\textit{\textbf{Observation 3}: Uneven RS completion causes RS--AG contention.}
Near the end of communication, some ranks finish their remaining rows early and start AllGather while other ranks still have pending ReduceScatter operations.
The resulting bandwidth contention slows down RS on the lagging ranks, which further delays their subsequent AG operations and extends the kernel tail.

Based on these observations, \X proposes a heuristic that tunes only the performance-critical chunks at the above positions with two strategies.
(1) \textit{Column splitting} preserves the chunk size but changes the execution order, processing the first $k$ column tiles of selected row blocks before the remaining columns.
(2) \textit{Chunk downsizing} replaces a window of chunks with smaller ones, reducing the amount of inflight ReduceScatter traffic and yielding bandwidth to other ranks.

For Observation 1, we split the first affected row block of the last-scheduled ranks at the boundary of its ready columns.
This allows their RS warps to process available chunks without waiting for the next GEMM wave.
For Observation 2, we downsize chunks on ranks that can yield bandwidth to lagging ranks.
For GEMM-head, we identify the first row whose GEMM tiles are not fully ready and downsize a window of chunks before this row.
For GEMM-tail, the window starts after the input rows required by the current GEMM wave, preserving the readiness of its critical inputs.
The window size and chunk size determine how much bandwidth is yielded, while its offset from the boundary determines when yielding begins.
We start with the smallest chunk size to maximize bandwidth yielding, and then refine the configuration by adjusting larger chunk sizes to allow finer-grained traffic control. 
We further tune the window offset to balance early bandwidth yielding against unnecessary delays to the rank's own progress.
For GEMM-head, we additionally split partially ready row blocks at later wave boundaries, as in Observation 1.
For Observation 3, we split the final row blocks of ranks that would otherwise initiate AG while substantial RS traffic remains in flight.
This postpones their row completion and reduces contention with the remaining RS operations on lagging ranks.
Consequently, \X only tunes the performance-critical chunks mentioned above, rather than exhaustively exploring the configurations of the entire ReduceScatter shard.

Column splitting considers at most $N_t$ split points, yielding $O(PN_t)$ candidates across $P$ ranks.
Chunk downsizing evaluates a constant number of window offsets and chunk sizes at each GEMM wave boundary, yielding $O(PWN_t)$ candidates for $W$ GEMM waves.
This reduces the search space to only hundreds of candidates per case, which makes offline tuning acceptable.

\subsection{Kernel-duration Simulator}
\begin{figure*}[t!]
    \includegraphics[width=1\linewidth]{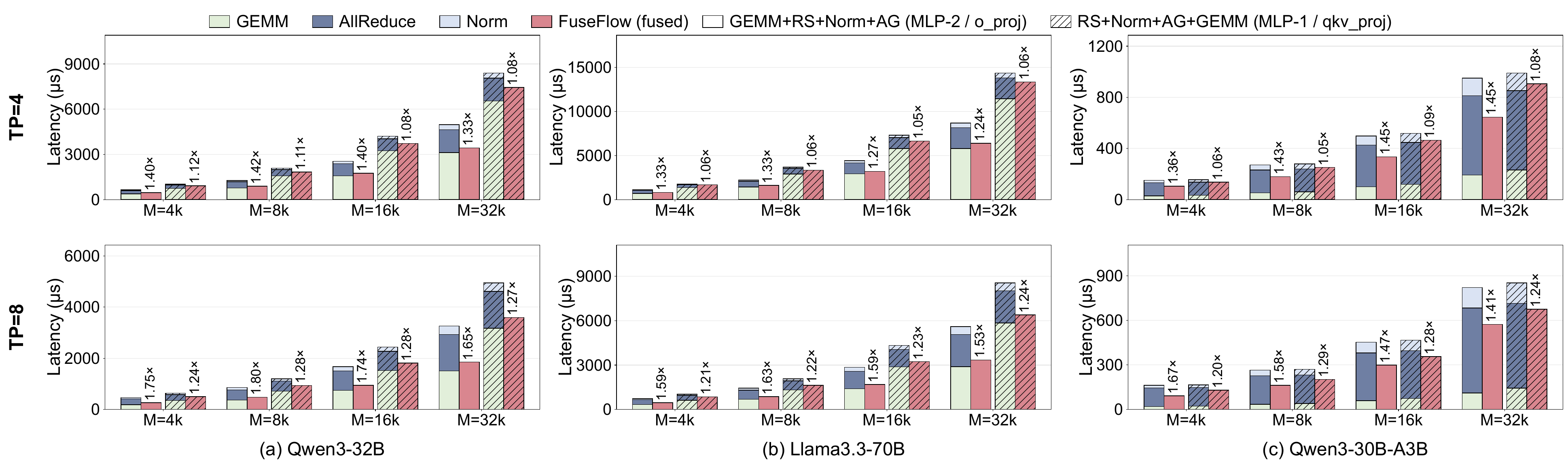}
    \centering
    \vspace{-1.5\baselineskip}
    \caption[Caption for LOF]{Operator-level performance of \X across various models and input token sizes.}
    \label{fig:operator_level_performance}
\end{figure*}

Although pruning reduces the search space to a few hundred candidates per problem shape, each candidate still typically requires warm-up and several timing runs to reduce measurement fluctuations, incurring substantial GPU profiling time.
To address this, \X implements a \textit{kernel-duration simulator} to estimate the kernel latency of each candidate, reducing tuning overhead.
The simulator consists of a control plane that tracks execution dependencies and a data plane that models communication progress.
Algorithm~\ref{alg:sim} indicates the overall event-driven simulation loop, in which the control plane dispatches tasks and synchronization events while the data plane continuously updates communication tasks progress.

\begin{algorithm}[t]
\caption{Event-Driven Kernel-Duration Simulator}
\label{alg:sim}
\begin{algorithmic}[1]
\small
\State \textbf{Input:} Per-rank chunk tables $\mathcal{T}=\{T_0,\dots,T_{P-1}\}$, GEMM schedule $\mathcal{G}$, profiled parameters $\Theta$ (link capacity $\eta C$, local overheads, $\Delta t$)
\State \textbf{Output:} Estimated kernel duration $T_{\mathrm{kernel}}$

\State $t \leftarrow 0$, $t_{\mathrm{rate}} \leftarrow -\infty$; initialize GEMM/RS/NormAG warp states and event queue $\mathcal{Q}$ from $\mathcal{T}, \mathcal{G}$

\While{any GEMM, RS, or NormAG task is unfinished}
    \State \Comment{\textit{Control Plane: process events due at time $t$}}
    \For{each event $e \in \mathcal{Q}$ with $e.\text{time} \le t$}
        \If{$e$ is GEMM mainloop completion}
            \State $d_{\mathrm{fence}} \leftarrow \Call{EstFenceDrain}{\text{in-flight RS}, \text{queued AG}, \Theta}$
            \State \Call{PushEvent}{$\mathcal{Q}$, $t + d_{\mathrm{fence}}$, \textsc{TileSignal}}
        \ElsIf{$e$ is \textsc{TileSignal}}
            \State mark tile ready; wake waiting RS warps; dispatch next wave in $\mathcal{G}$
        \ElsIf{$e$ is RS chunk completion}
            \State update row counters; trigger NormAG if row full; claim next chunk in $T_r$
        \ElsIf{$e$ is RMSNorm completion}
            \State enqueue open-loop AG stores for the row
        \EndIf
    \EndFor

    \State \Comment{\textit{Data Plane: update link-level bandwidth sharing}}
    \If{active warp classes changed \textbf{or} $t - t_{\mathrm{rate}} \ge \Delta t$}
        \State $(\mathbf{r}, \mathbf{a}) \leftarrow \Call{EstDemands}{\text{active RS/AG warps}, \Theta}$
        \State $(\mathbf{TX}, \mathbf{RX}) \leftarrow \Call{ByteModel}{\mathbf{r}, \mathbf{a}, \Theta}$ \Comment{w/ folded AG write-resp}
        \State $s \leftarrow \Call{SolveScale}{\mathbf{TX}, \mathbf{RX}, \eta C}$ \Comment{common $s \in (0,1]$ saturating max link}
        \State update RS/AG progress rates with $(s \cdot \mathbf{r}, s \cdot \mathbf{a})$; $t_{\mathrm{rate}} \leftarrow t$
    \EndIf

    \State \Comment{\textit{Advance simulation clock}}
    \State $t_{\mathrm{next}} \leftarrow \min\!\big(\Call{NextEvent}{\mathcal{Q}},\, \Call{NextCommDone}{},\, t_{\mathrm{rate}} + \Delta t\big)$
    \State \Call{AdvanceProgress}{$t_{\mathrm{next}} - t$}; $t \leftarrow t_{\mathrm{next}}$
\EndWhile

\State \Return $T_{\mathrm{kernel}} \leftarrow t + t_{\mathrm{tail}}$
\end{algorithmic}
\end{algorithm}


\textbf{Control Plane.}
The control plane employs an event-driven state machine that tracks execution dependencies across GEMM, RS, and NormAG warps.
Each CTA executes its assigned GEMM tiles in static dispatch order, advancing each wave according to its profiled mainloop latency.
Each RS warp claims chunks from its rank's chunk table, waits until the corresponding GEMM tiles from all TP ranks are ready, executes \texttt{multimem.ld\_reduce} instruction, and updates the per-row completion counters.
Once all column tiles of a row are reduced, the NormAG warp performs normalization and issues the corresponding AllGather stores.
Most local execution and synchronization overheads above can be estimated through one-time offline profiling.
The only hard-to-predict event is the system-scope barrier (\texttt{fence.acq\_rel.sys}) issued at each GEMM tile epilogue (GEMM-head) or NormAG row completion (GEMM-tail) before signaling data readiness, whose latency fluctuates significantly with concurrent traffic.
After deep dive, we conclude that this fence drains pending system-scope memory transactions on the local GPU to guarantee system-wide visibility, including prior inflight ReduceScatter batches and queued AllGather stores, which is confirmed by our hardware microbenchmarks.
We therefore estimate its completion time  from the simulated drain time of currently inflight ReduceScatter and queued AllGather traffic on the local rank.
This couples communication congestion back into the control plane, allowing subsequent GEMM wave arrivals (or \texttt{tile\_ready} signals in GEMM-tail) to reflect realistic synchronization stalls, instead of only estimating it by a simple profiling.

\textbf{Data Plane.}
The data plane models the progress of concurrent ReduceScatter and AllGather operations by accounting for their link-level traffic and bandwidth sharing.
We first decompose each RS and AG instruction into the transmit (TX) and receive (RX) traffic.
Specifically, let $r_i$ and $a_i$ denote the instantaneous RS (\texttt{multimem.ld\_reduce}) and AG (\texttt{multimem.st}) instruction rates on rank $i$, and let $U$ be the payload size per instruction (512\,B per warp for Multimem operation).
Defining per-rank payload rates $R_i = r_i U$, $M_i = a_i U$, and aggregate rates $R_{\mathrm{tot}} = \sum_{j=0}^{P-1} R_j$ and $M_{\mathrm{tot}} = \sum_{j=0}^{P-1} M_j$, the link-level TX and RX traffic on rank $i$ can be modeled as:
\begin{align}
\mathrm{TX}_i &= (1 + h_d)(R_{\mathrm{tot}} + M_i) + h_w M_{\mathrm{tot}} + h_q R_i, \label{eq:tx_bytes}\\
\mathrm{RX}_i &= (1 + h_d)(M_{\mathrm{tot}} + R_i) + h_q R_{\mathrm{tot}} + h_w M_i \cdot f(u_i), \label{eq:rx_bytes}
\end{align}
where $h_d$, $h_q$, and $h_w$ denote the protocol overhead ratios of data packet headers, read requests, and write responses, respectively.
Intuitively, each RS reduction pulls partial sums from all ranks' TX ($R_{\mathrm{tot}}$) and returns reduced results to the issuer's RX ($R_i$), whereas every AG broadcast transmits from the issuer's TX ($M_i$) to all ranks' RX ($M_{\mathrm{tot}}$) and generates write responses back to the sender.
All components except the sender's incoming AG write responses are analytically deterministic from payload sizes and link-layer protocol headers.
Under high link utilization, the switch egress can fold these write responses.
We observe that the folding ratio depends on the current traffic load and thus estimate it using a load-bucketed lookup strategy.
For bandwidth sharing, we adopt a simple yet effective strategy.
We first estimate the instantaneous bandwidth demand of each active RS and AG task.
We then estimate the traffic on each rank's TX and RX links, and identify the most heavily loaded link.
If its demand exceeds the effective link bandwidth, we scale all active flows by a common scaling factor $s\in(0,1]$, so that the bottleneck link is exactly saturated.
The resulting bandwidth allocation determines the progress of RS and AG traffic, which in turn drives the control-plane events.

Since the simulator provides approximate estimates, we further select the Top-$K$ candidates based on their predicted latency and benchmark them on GPUs to identify the best configuration.
We evaluate the impact of $K$ in \S~\ref{sec:ablation_study}.
Notably, for LLM inference with variable-length inputs, we can pre-search for the representative GEMM sizes and apply nearest neighbor matching for unseen cases, avoiding the tuning latency for end-to-end performance.
\section{Evaluation}
\label{sec:evaluation}
\begin{figure*}[t!]
    \includegraphics[width=1\linewidth]{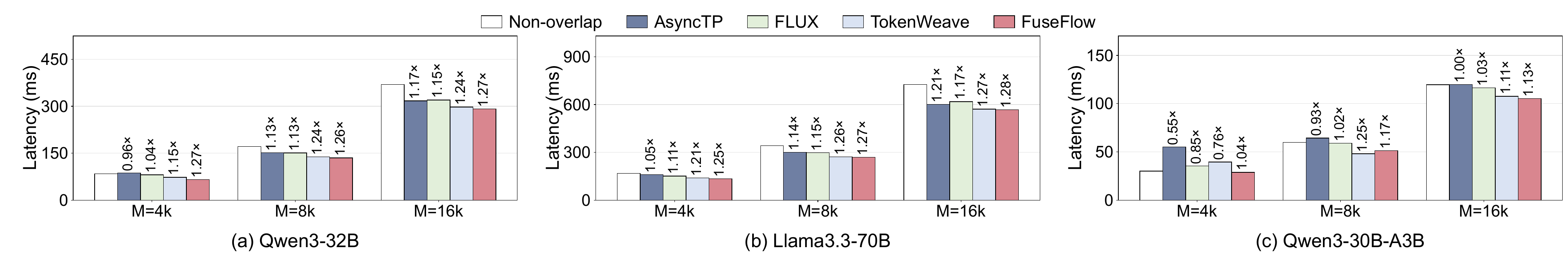}
    \centering
    \vspace{-1\baselineskip}
    \caption[Caption for LOF]{End-to-end performance comparison across various models and input token sizes.}
    \label{fig:end_to_end_latency}
\end{figure*}

We implement \X in 7.4K lines of CUDA C++ and Python atop the templated GEMMs from CUTLASS~\cite{cutlass}, and integrate it into SGLang~\cite{zheng2024sglang} with an additional 2K lines of code.
Our evaluation aims to answer the following questions:
(1) How does \X compare to state-of-the-art overlapping methods in end-to-end inference performance (\S\ref{sec:end_to_end_performance})? (2) How do the several core techniques in \X contribute to performance (\S\ref{sec:ablation_study})? 

\vspace{-0.5\baselineskip}
\subsection{Experimental Setup}
\noindent\textbf{Testbed.}
We conduct our experiments on a server equipped with eight NVIDIA Hopper GPUs, 180 Intel Xeon CPU cores, and 1.8 TB of host memory.
The GPUs are interconnected via NVSwitch, providing 900 GB/s of intra-node NVLink bandwidth.
\X is implemented on CUDA 13.0~\cite{cuda}, NCCL 2.29~\cite{nccl}, PyTorch 2.13~\cite{paszke2019pytorch} and CUTLASS 4.7.0~\cite{cutlass}, and we run all baselines on the same software stack to ensure a fair comparison.

\noindent\textbf{Workloads.}
We benchmark \X's GEMM+RS+Norm+AG and RS+Norm+AG+GEMM fused kernels at both operator-level and end-to-end evaluations.
Our evaluation covers two open-source dense models, Qwen3-32B~\cite{yang2025qwen3} and Llama-3.3-70B~\cite{grattafiori2024llama}, and one MoE model, Qwen3-30B-A3B~\cite{yang2025qwen3}, under different TP configurations.
We further benchmark \X across approximately 50 GEMM shapes derived from real-world workloads.
Specifically, we vary the output matrix size ($M \times N$, fixed $N=8$k) and reduction dimension ($K$) to study performance under different computation-to-communication ratios.

\noindent\textbf{Baseline.}
For operator-level evaluation, we compare the combined latency of GEMM, AllReduce, and normalization against a non-overlapping baseline, since existing methods do not directly support such four-operator fusion.
The non-overlap baseline is the sequential execution of GEMM and communication by calling cuBLAS and NCCL APIs, respectively.
For end-to-end evaluation, we compare \X against both decomposition- and fusion-based methods:
\noindent(1) \textit{AsyncTP}~\cite{async_tp} by PyTorch~\cite{paszke2019pytorch} adopts computation decomposition to overlap communication with computation.
\noindent(2) \textit{FLUX}~\cite{chang2024flux} implements GEMM+RS and AG+GEMM fusion, integrating communication into the GEMM epilogue or prologue to enable fine-grained overlap.
\noindent(3) \textit{TokenWeave}~\cite{gond2026tokenweave} fuses ReduceScatter, normalization, and AllGather into a single kernel, and adopts wave-aware token splitting to overlap communication with computation.
We use SGLang~\cite{zheng2024sglang} as the serving framework to evaluate end-to-end inference latency and throughput, with prefill chunk size set to 16384.

\subsection{End-to-End Performance}
\label{sec:end_to_end_performance}

\noindent\textbf{Operator-level Performance.}
Figure~\ref{fig:operator_level_performance} presents the operator-level performance of \X across three models under different TP configurations.
We report the speedup of each implementation normalized to the non-overlapping baseline.
Across all configurations, \X consistently outperforms the baseline, achieving 1.24--1.80$\times$ speedup for GEMM+RS+Norm+AG and 1.05--1.29$\times$ for RS+Norm+AG+GE\allowbreak MM.
The performance gains are generally more pronounced under TP=8.
Specifically, the GEMM-head mega kernel achieves up to 1.80$\times$, 1.63$\times$, and 1.67$\times$ speedup on Qwen3-32B, Llama-3.3-70B, and Qwen3-30B-A3B, respectively, while the GEMM-tail mega kernel achieves up to 1.28$\times$, 1.24$\times$, and 1.29$\times$ speedup.
Notably, GEMM-head mega kernel generally achieves higher speedups than the GEMM-tail one.
The reason behind is that GEMM-head kernel allows ReduceScatter and NormAG to process completed GEMM outputs while subsequent GEMM waves continue.
In contrast, GEMM-tail kernel must wait until all rows of an input tile have completed ReduceScatter, normalization, and AllGather before the corresponding GEMM computation.
This dependency delays GEMM execution and limits the opportunities for overlapping computation with communication.
Meanwhile, GEMM accounts for a larger fraction of the execution time in GEMM-tail, limiting the relative speedup achievable through communication overlap.
Overall, the experimental results demonstrate the strong effectiveness of \X across both dense and MoE models.

\noindent\textbf{End-to-end Performance.}
\begin{figure}[t]
     \centering
     \includegraphics[width=1\linewidth]{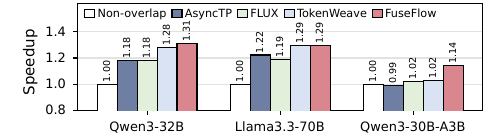}
     \vspace{-1.5\baselineskip}
     \caption[Caption for LOF]{End-to-end throughput comparison.}
     \label{fig:thoughput_speedup}
     \vspace{-1\baselineskip}
\end{figure}
Figure~\ref{fig:end_to_end_latency} presents the end-to-end inference latency across three models and different token sizes.
Across all configurations, \X consistently outperforms the non-overlapping baseline, achieving 1.04--1.28$\times$ speedup.
Compared with state-of-the-art overlapping methods, \X matches or outperforms all baselines in every setting except one, achieving up to 1.21$\times$ speedup over the best competing method.
Notably, though TokenWeave achieves the most comparable performance to \X, its two-batch overlap requires intrusive modifications to the serving framework, and its decomposition-based strategy may compromise the performance of other operators.
These results demonstrate that \X effectively reduces end-to-end inference latency across both dense and MoE models.

Figure~\ref{fig:thoughput_speedup} evaluates the end-to-end inference throughput.
Compared with the non-overlapping baseline, \X achieves 1.31$\times$, 1.29$\times$, and 1.14$\times$ throughput speedups on Qwen3-32B, Llama-3.3-70B, and Qwen3-30B-A3B, respectively.
\X also achieves the highest throughput among all evaluated methods, with up to 1.12$\times$ improvement over the strongest baseline.
Overall, these results show that the operator-level performance gains of \X translate into end-to-end inference improvements.

\noindent\textbf{Theoretical Analysis.}
\begin{figure}[t]
     \centering
     \includegraphics[width=1\linewidth]{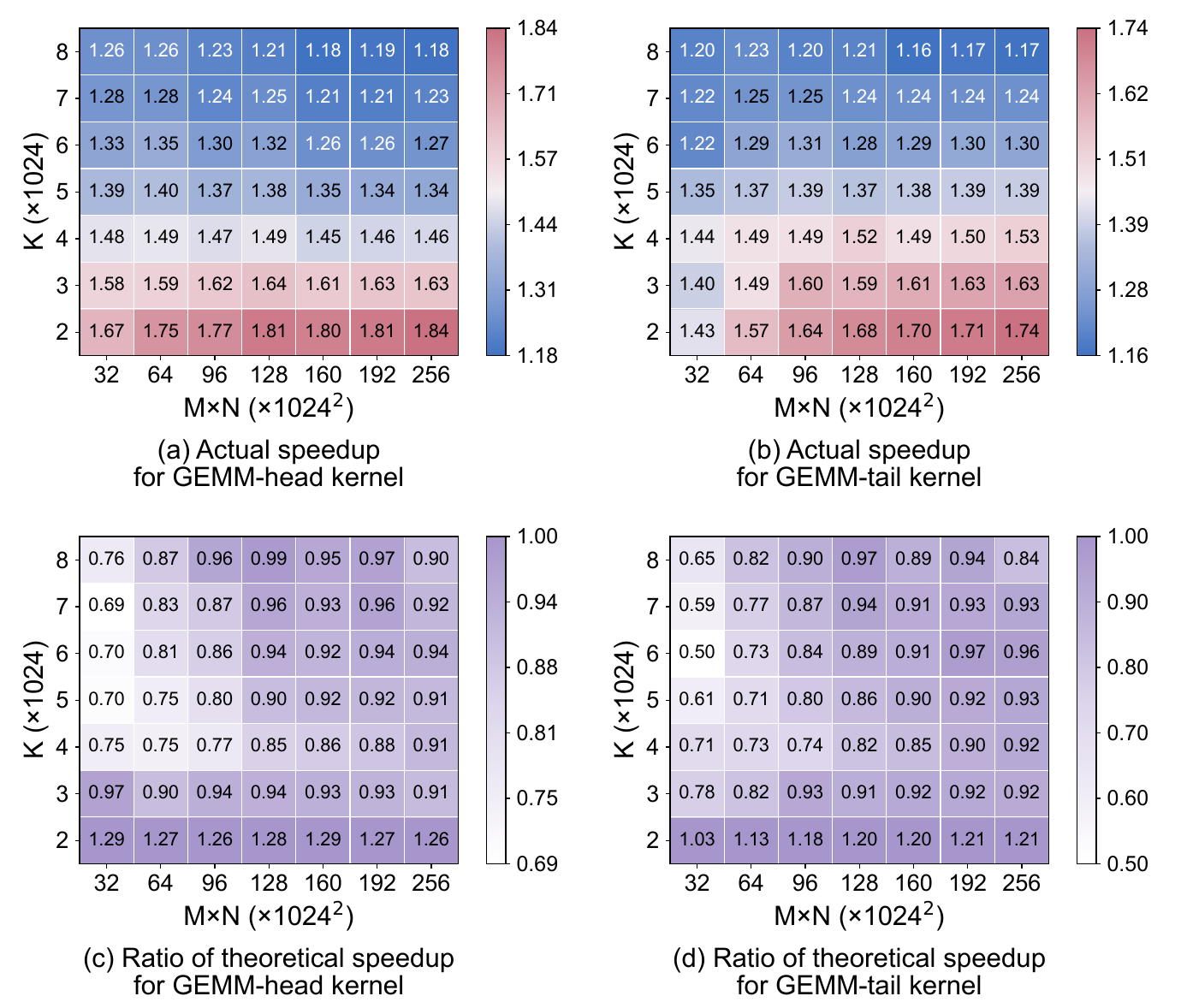}
     \vspace{-2\baselineskip}
     \caption[Caption for LOF]{Performance heatmap across various shapes.}
     \label{fig:performance_heatmap}
\end{figure}
We further evaluate \X across different GEMM shapes with varying computation-to-communication ratios.
Figures~\ref{fig:performance_heatmap}(a) and (b) report the speedup over the naive non-overlapping baseline.
Across all configurations, \X achieves 1.18--1.84$\times$ speedup for GEMM-head and 1.16--1.74$\times$ for GEMM-tail.
For both variants, the speedup generally increases as $K$ decreases, with communication accounting for a larger fraction of the non-overlapping latency.
In contrast, the impact of $M\times N$ varies with $K$ and the kernel variant.

We then evaluate how closely \X approaches the theoretical upper bound of computation and communication overlapping.
Figure~\ref{fig:performance_heatmap}(c) and (d) compares the speedup to a theoretical upper bound.
Notably, we use the same CUTLASS GEMM implementation in the non-overlapping baseline here to isolate the performance gains from computation-communication overlap.
This ensures that the comparison is not affected by shape-dependent performance variations between different GEMM implementations, such as CUTLASS and cuBLAS.
Specifically, the achieved reduction is the latency saved by \X compared to non-overlapping method, while the theoretical upper bound is the AllReduce latency (if computation is the bottleneck) or the combined GEMM and normalization latency (if communication is the bottleneck).
Across most configurations, \X achieves over 85\% of the theoretical overlap benefit.
For smaller $M \times N$, the ratio tends to decrease as synchronization and pipeline coordination overheads become more significant relative to the smaller communication workload.
In contrast, when $K=2048$, the ratio can exceed 1, reaching up to 1.29$\times$ for GEMM-head and 1.21$\times$ for GEMM-tail.
In these communication-dominated settings, the fused RS+Norm+AG is more efficient than separate AllReduce and normalization, providing additional latency savings beyond computation-communication overlap.
Overall, these results demonstrate that \X approaches the theoretical overlap limit across a wide range of GEMM shapes while further benefiting from communication-normalization fusion.

\subsection{Ablation and Sensitivity Studies}
\label{sec:ablation_study}

\noindent\textbf{Performance Breakdown.}
\begin{table}[t]
    \centering
    \caption{Operator-level speedup breakdown.}
    \vspace{-0.5\baselineskip}
    \label{tab:operator_speedup_breakdown}
    \footnotesize
    \setlength{\tabcolsep}{5pt}
    \renewcommand{\arraystretch}{1.15}
    \resizebox{\columnwidth}{!}{
    \begin{tabular}{lccc}
        \toprule
        \textbf{Method}
        & \textbf{\makecell{32B}}
        & \textbf{\makecell{70B}}
        & \textbf{\makecell{30B-A3B}} \\
        \midrule
        Non-overlapping               & 1.00 & 1.00 & 1.00 \\
        Naive implementation               & 1.32$\times$ & 1.30$\times$ & 1.26$\times$ \\
        + swizzling       & 1.59$\times$ & 1.54$\times$ & 1.37$\times$ \\
        + chunk-level    & 1.71$\times$ & 1.60$\times$ & 1.51$\times$ \\
        + synchronization overlap    & 1.74$\times$ & 1.62$\times$ & 1.52$\times$ \\
        + chunk tuning    & 1.80$\times$ & 1.63$\times$ & 1.58$\times$ \\
        \bottomrule
    \end{tabular}
    }
    \vspace{-1.5\baselineskip}
\end{table}
As is depicted in Table~\ref{tab:operator_speedup_breakdown}, we take GEMM-head kernel as an example to present a detailed breakdown of the cumulative speedup from our proposed techniques across different models with M=8k.
The naive mega kernel implementation already achieves 1.26--1.32$\times$ speedup through fine-grained producer-consumer pipeline.
Compared with the preceding configuration, rank-interleaved swizzling further improves performance by 8.7--20.5\% by balancing RS workloads across TP ranks.
Additionally, chunk-level communication provides around 3.9--10.2\% improvement by addressing the granularity mismatch between GEMM and normalization.
Synchronization overlap further reduces latency by 0.7--1.8\%, while chunk tuning contributes another 0.7--3.8\%.
Together, these optimizations achieve 1.58--1.80$\times$ speedup over the non-overlapping baseline.

\noindent\textbf{Ablation Study.}
We further examine whether the key design choices inside \X are necessary and optimized.

\begin{table}[t]
    \centering
    \caption{Case Study: Tuned chunk configuration of the GEMM-head mega kernel for Qwen3-32B (M=8K).}
    \vspace{-0.5\baselineskip}
    \label{tab:case_study_qwen32b_8k}
    \footnotesize
    \setlength{\tabcolsep}{3pt}
    \renewcommand{\arraystretch}{1.15}
    \resizebox{\columnwidth}{!}{
        \begin{tabular}{llll}
        \toprule
        \textbf{Primitive} & \textbf{Ranks} & \textbf{Location} & \textbf{Setting} \\
        \midrule
        \multirow{4}{*}{\makecell[l]{Chunk\\downsizing}}
            & 2--3                  & wave row 384, offset 32                   & rows 256--351: $1{\times}1$ \\
            \cmidrule(l){2-4}
            & \multirow{2}{*}{4--5} & \multirow{2}{*}{wave row 256, offset 4}  & rows 164--251: $1{\times}1$ \\
            &                       &                                           & rows 148--163: $1{\times}2$ \\
            \cmidrule(l){2-4}
            & 6--7                  & wave row 640, offset 64                   & rows 516--575: $1{\times}1$ \\
        \midrule
        \multirow{2}{*}{\makecell[l]{Column\\splitting}}
            & 2--3 & last tile (rows 896--1023) & N-tiles 0--15 first \\
            & 6--7 & last tile (rows 896--1023) & N-tiles 0--11 first \\
        \bottomrule
    \end{tabular}
    }
\end{table}

\begin{figure}[t]
     \centering
     \includegraphics[width=1\linewidth]{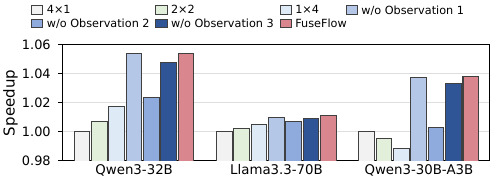}
     \vspace{-1.5\baselineskip}
     \caption[Caption for LOF]{Ablation study on several design choices of performance-critical chunks (GEMM-head, M=8k).}
     \label{fig:ablation_chunk}
     \vspace{-1.5\baselineskip}
\end{figure}

\noindent\underline{1) Performance-critical chunks.}
As is depicted in Table~\ref{tab:case_study_qwen32b_8k}, we first present a case study of the tuned chunk configuration for the GEMM-head mega kernel on Qwen3-32B with M=8k.
\X applies chunk downsizing to ranks 2--7 near different GEMM wave boundaries, primarily using the smallest chunk shape, with an additional $1\times2$ transition on ranks 4 and rank 5.
For column splitting, ranks 2, 3, 6 and 7 process the first 16 and 12 $N$-tiles of the final row block, respectively, before the remaining columns.
As shown in Figure~\ref{fig:ablation_chunk}, tuning only these performance-critical chunks achieves 1.036$\times$ speedup over the best uniform chunk configuration.

Figure~\ref{fig:ablation_chunk} then uses the GEMM-head mega kernel to evaluate the several design choices in \X with M=8k.
We first compare different uniform chunk shapes.
For the GEMM-dominated Qwen3-32B and Llama3.3-70B, $1\times\mathit{Vec}$ achieves the best performance, outperforming $\mathit{Vec}\times1$ by 1.7\% and 0.5\%, respectively.
In contrast, for the communication-dominated Qwen3-30B-A3B, $\mathit{Vec}\times1$ outperforms $1\times\mathit{Vec}$ by 1.1\%, which justifies our design choice of the maximum-size chunk shape.
We further evaluate the contribution of each observation by disabling its corresponding optimization.
Observation 1 provides modest gains of 0.14\% and 0.10\% on Llama3.3-70B and Qwen3-30B-A3B, respectively, with no improvement on Qwen3-32B.
Observation 2 contributes 2.97\%, 0.44\%, and 3.53\% improvements across three models. 
Observation 3 provides additional 0.6\%, 0.2\%, and 0.5\% speedup on the three models, respectively.
Overall, the tuned configurations achieve 1.036$\times$, 1.007$\times$, and 1.038$\times$ speedup over the best uniform chunk configuration on the three models.

\begin{figure}[t]
     \centering
     \includegraphics[width=1\linewidth]{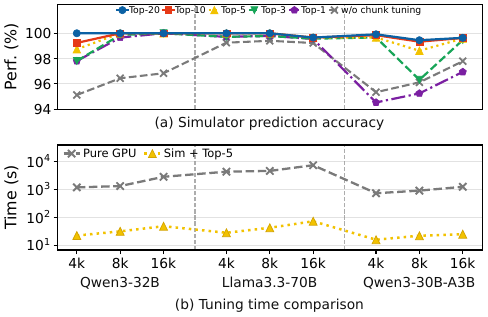}
     \vspace{-1.5\baselineskip}
     \caption[Caption for LOF]{Performance of kernel-duration simulator.}
     \label{fig:simulator_performance}
     \vspace{-1\baselineskip}
\end{figure}

\noindent\underline{2) Kernel-duration simulator.}
Figure~\ref{fig:simulator_performance}(a) evaluates the effectiveness of the kernel-duration simulator.
We report the performance of the Top-$K$ candidates selected by the simulator, normalized to the optimal configuration found through exhaustive GPU profiling.
While Top-1 achieves only 94.53--100\% of the optimal performance, Top-5 achieves at least 98.63\% of the optimal performance across all nine cases.
Increasing $K$ beyond five provides marginal additional gains.
We therefore empirically select $K=5$ to balance tuning overhead and configuration quality.

\begin{figure}[t]
     \centering
     \includegraphics[width=1\linewidth]{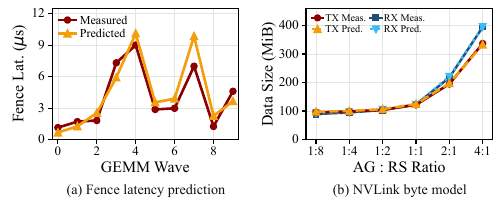}
     \vspace{-1\baselineskip}
     \caption[Caption for LOF]{Validation of kernel-duration simulator.}
     \label{fig:simulator_abalation}
\end{figure}

We further validate the two core components of the simulator in Figure~\ref{fig:simulator_abalation}: fence latency estimation in the control plane and the NVLink byte model in the data plane.
Figure~\ref{fig:simulator_abalation}(a) compares the predicted and measured \texttt{fence.acq\_rel.sys} latencies across ten consecutive GEMM waves on Qwen3-32B ($M=8$k, TP8).
The model captures both the typical latency of 1--3\,$\mu$s and the increases to 7--9\,$\mu$s under communication contention, achieving a mean absolute error of 1.05\,$\mu$s.
Figure~\ref{fig:simulator_abalation}(b) evaluates the NVLink byte model under different RS and AG traffic ratios.
We fix the RS output size at 10\,MiB per GPU and vary the AG payload from 1.25 to 40\,MiB per GPU, corresponding to AG-to-RS ratios from 1:8 to 4:1.
For each configuration, we collect NVLink TX and RX counters over 60 kernel launches and report the average traffic per GPU per launch.
Across all configurations, the predicted traffic differs from hardware measurements by at most 2.5\% for TX and 4.2\% for RX.

Additionally, we compare the tuning time of the simulator with Top-5 GPU profiling against exhaustive GPU tuning.
As shown in Figure~\ref{fig:simulator_performance}(b), the simulator-based approach takes only 16.3--74.6 seconds, compared with 750--7,541 seconds for exhaustive GPU tuning.
This demonstrates up to 153.3$\times$ reduction in tuning time.
Notably, the CPU simulation itself takes only 1.3--15.6 seconds across these cases.
These results indicate that \X can identify near-optimal chunk configurations at $O(s)$ level, substantially reducing offline tuning overhead.

\section{Discussion}
\label{sec:discussion}

\noindent\textbf{Applicability to Small-M Workloads.}
For small M workload, as in the decode phase, GEMMs execute in fewer waves, providing limited computation to overlap communication.
Meanwhile, mega kernel fusion introduces additional synchronization overhead, which may outweigh the benefits of overlapping.
Therefore, \X uses offline profiling to select between the mega-kernel solution and a separate GEMM followed by a fused RS+Norm+AG kernel, similar to TokenWeave~\cite{gond2026tokenweave}.

\noindent\textbf{Multi-node Support.}
\X primarily targets intra-node TP communication and cannot directly support multi-node execution, as its communication relies on Multimem PTX instructions restricted to intra-node communication.
However, TP typically operates within a node due to its high communication overhead.
Moreover, the producer-consumer pipeline, rank-interleaved swizzling, and chunk-level communication can potentially be extended to multi-node settings with a different communication backend.
Therefore, we leave the extension to multi-node support as our future work.

\section{Related Work}
\label{sec:related_work}

\noindent\textbf{Mega Kernel.}
Meld~\cite{he2026taming}, MPK~\cite{cheng2026mpk} and Syncopate~\cite{qiang2026syncopate} fuse communication operators with SM specialization.
However, dedicating SM resources to non-GEMM operations can compromise GEMM efficiency.
MegaMoE~\cite{deepgemm2025}, Comet~\cite{zhang2025comet} and FlashMoE~\cite{aimuyo2026flashmoe} overlap expert communication with computation through warp specialization.
However, these designs primarily target expert parallelism and cannot be directly applied to TP communication.
NVIDIA provides programmatic dependent launch~\cite{pdl} to hide launch latency and overlap independent loads, but its built-in synchronization operates only at grid granularity.

\noindent\textbf{Communication Optimization.}
Prior works also optimize communication primitives directly.
NCCL~\cite{nccl}, VCCL~\cite{zhang2025vccl} and NCCLX~\cite{si2025ncclx} offload communication from GPU to CPU to reduce SM competition for computation.
TCCL \cite{kim2024tccl}, TECCL \cite{liu2024rethinking}, MCCS \cite{wu2024mccs}, AutoCCL \cite{xu2025autoccl} and ResCCL \cite{liu2025resccl} optimize the CC scheduling and configuration by topology, traffic workload and user information.
However, optimizing communication alone does not eliminate its latency from the forward critical path, making it less effective than kernel fusion methods.

\vspace{-0.5\baselineskip}
\section{Conclusion}
\label{sec:conclusion}

This paper presents \X, a general and efficient mega kernel for computation and communication overlapping.
\X designs a producer-consumer pipeline with rank-interleaved swizzling and chunk-level communication for high kernel efficiency.
\X also prunes the tuning space by identifying performance-critical chunks and implements a kernel-duration simulator for tuning at $O(s)$ level.
Experimental data shows that \X achieves up to 1.84$\times$ speedup through overlapping and up to 1.31$\times$ higher throughput in end-to-end inference.



\bibliographystyle{ACM-Reference-Format}
\bibliography{reference}

\end{document}